# Modeling continuous variable quantum key distribution over space-division multiplexed multicore fibers

IVANA GASULLA,[1] FRANCISCO JAVIER FRAILE,[2] AND JOSÉ CAPMANY[1,*]

[1]*ITEAM Research Institute, Universitat Politècnica de València, Camino de Vera, 46022 Valencia, Spain*

[2]*Dept. Teoría de la Señal y Comunicaciones, Universidad de Vigo, ETS Ingenieros de Telecomunicación, Campus Universitario, E-36310 Vigo, Spain*

[*]*jcapmany@iteam.upv.es*

**Abstract:** We extend a crosstalk aware model of space division multiplexed quantum key distribution in multicore fibers, previously developed for decoy-state BB84 [Opt. Express **27**(5), 7047 (2019)], to Gaussian modulated coherent state continuous-variable QKD with homodyne or heterodyne detection. Inter-core crosstalk from quantum and classical cores is mapped onto untrusted excess noise, and the per-core modulation variances become coupled optimization variables. For 7-core fibers, continuous-variable QKD is more sensitive than discrete-variable QKD to crosstalk among quantum cores, because leaked power scales with the modulation variance, but tolerates co-propagating classical channels better, reaching about 10 km instead of about 2 km in a homogeneous fiber with a coupling coefficient of $10^{-11}$ $m^{-1}$. Local-oscillator mode selectivity adds a protocol-intrinsic isolation that relaxes fiber design requirements.

## 1. Introduction

Quantum key distribution (QKD) allows two remote parties to establish a secret key whose security rests on the laws of quantum physics rather than on computational assumptions [1,2]. Its deployment in operational networks depends on sharing the fiber infrastructure with classical traffic and on scaling the secret-key throughput. Space-division multiplexing (SDM) in multicore fibers (MCFs) addresses both needs [3]: independent cores can carry parallel quantum channels, and quantum and classical channels can be assigned to different cores instead of different wavelengths of the same core. Several experiments have demonstrated discrete-variable (DV) QKD over MCFs, including coexistence with classical data [4], high-dimensional encoding across cores [5,6] and, recently, field-deployed coexistence with more than 100 Tb/s of classical traffic [7].

In Ref. [8] we reported a system model for SDM-QKD based on the decoy-state BB84 protocol, in which inter-core crosstalk enters the quantum bit error rate (QBER) of each core as an additional background contribution. Because the optimum mean photon number of each channel depends on its QBER, and the QBER of a core depends on the photon numbers launched in its neighbors, the model leads to a set of coupled implicit equations whose solution gives the net key rate per core. The model showed that homogeneous MCFs support parallel QKD channels, whereas coexistence with classical channels requires heterogeneous, ultralow-crosstalk designs.

Continuous-variable (CV) QKD with Gaussian-modulated coherent states [9,10] offers a different set of trade-offs [11,12]. It uses shot-noise-limited coherent receivers built from standard telecommunication components instead of single-photon detectors, and the local oscillator (LO) acts as an intrinsic, mode-selective filter, which is attractive for coexistence with classical channels [13,14]. Its key rate, however, is limited by excess noise, which is precisely the quantity that crosstalk degrades. Experiments have measured the excess noise induced by classical channels in a 19-core fiber [15] and demonstrated parallel CV-QKD over a 15 km MCF using one core for remote frequency locking of the LO [16]. A system model that relates the MCF coupling coefficients, the channel allocation and the per-core modulation to the attainable key rate, comparable with the DV model of Ref. [8], has not been reported.

In this paper we extend the model of Ref. [8] to CV-QKD. Section 2 recalls the SDM scenarios. Section 3 maps inter-core crosstalk from quantum and classical cores onto untrusted excess noise and formulates the coupled optimization of the modulation variances, both as a non-cooperative fixed point and as a cooperative choice of the cores that carry key. Section 4 summarizes the fiber and system parameters. Section 5 compares CV- and DV-QKD over homogeneous and heterogeneous 7-core fibers, and quantifies the isolation provided by the LO mode selectivity. Section 6 discusses the limitations of the model and Section 7 concludes.

## 2. SDM scenarios for CV-QKD

We consider an MCF with $N$ single-mode cores, of which $N_q$ carry CV-QKD channels and $N - N_q$ carry classical channels, in the multiple-input multiple-output (MIMO), single-input multiple-output (SIMO) and multiple-input single-output (MISO) configurations of Ref. [8]. Each quantum core $n$ links a transmitter (Alice #$n$) that prepares coherent states $|\alpha_n\rangle$, with both quadratures drawn from a zero-mean Gaussian distribution of variance $V_{A,n}$ in shot-noise units (SNU), and a coherent receiver (Bob #$n$) that measures one quadrature (homodyne) or both (heterodyne) against an LO. The LO can be transmitted in a dedicated core, which SDM makes natural [16], or generated locally at Bob with pilot-aided phase recovery [17–19]. A transmitted LO, or any bright pilot, must itself be counted as a classical neighbor in the crosstalk budget.

Two properties distinguish CV from DV channels in this setting. First, the receiver is sensitive only to light in the spatiotemporal, spectral and polarization mode of the LO; crosstalk outside that mode is rejected without optical filtering. Second, security is evaluated from the covariance matrix of the measured data, so all noise that cannot be attributed to the trusted receiver, including crosstalk, is conservatively assigned to the eavesdropper. In the MISO configuration the quantum transmitters share the receiver by time-division multiplexing, so crosstalk between simultaneously active quantum cores vanishes and only classical cores contribute; the MIMO configuration is therefore the worst case for quantum-to-quantum crosstalk and is the one analyzed below.

## 3. Model for SDM CV-QKD transmission

### *3.1 Single-channel key rate*

We consider the GG02 protocol with reverse reconciliation, collective attacks and the asymptotic regime, whose security follows from the optimality of Gaussian attacks [20,21]. The secret key rate per symbol (channel use) is

$$K = \beta I_{AB} - \chi_{BE}, \tag{1}$$

where $\beta$ is the reconciliation efficiency, $I_{AB}$ the mutual information between Alice and Bob, and $\chi_{BE}$ the Holevo bound on the information of the eavesdropper about Bob's data. For a channel of transmittance $T$ and excess noise $\xi$ referred to the channel input [22,23],

$$I_{AB} = \frac{\nu}{2} \log_2 \frac{V + \chi_{\text{tot}}}{1 + \chi_{\text{tot}}}, \quad \chi_{\text{tot}} = \chi_{\text{line}} + \frac{\chi_{\text{det}}}{T}, \quad \chi_{\text{line}} = \frac{1}{T} - 1 + \xi, \tag{2}$$

with $V = V_A + 1$, $\nu = 1$ for homodyne and $\nu = 2$ for heterodyne detection. The trusted receiver noise, for detection efficiency $\eta$ and electronic noise $v_{\text{el}}$, is

$$\chi_{\text{hom}} = \frac{1 - \eta + v_{\text{el}}}{\eta}, \qquad \chi_{\text{het}} = \frac{2 - \eta + 2v_{\text{el}}}{\eta}. \tag{3}$$

The Holevo bound is $\chi_{BE} = G(\lambda_1) + G(\lambda_2) - G(\lambda_3) - G(\lambda_4)$, with $G(x) = \frac{x+1}{2} \log_2 \frac{x+1}{2} - \frac{x-1}{2} \log_2 \frac{x-1}{2}$. The symplectic eigenvalues $\lambda_{1,2}$ of the Alice–Bob covariance matrix are

$$\lambda_{1,2}^2 = \frac{1}{2} \left[ A \pm \sqrt{A^2 - 4B} \right], \tag{4}$$

$$A = V^2(1 - 2T) + 2T + T^2(V + \chi_{\text{line}})^2, \qquad B = T^2(V\chi_{\text{line}} + 1)^2,$$

and $\lambda_{3,4}^2 = \frac{1}{2}\left[C \pm \sqrt{C^2 - 4D}\right]$ are those of the conditional state, with [22,23]

$$C_{\text{hom}} = \frac{A\chi_{\text{hom}} + V\sqrt{B} + T(V + \chi_{\text{line}})}{T(V + \chi_{\text{tot}})}, \quad D_{\text{hom}} = \sqrt{B}\,\frac{V + \sqrt{B}\chi_{\text{hom}}}{T(V + \chi_{\text{tot}})}, \tag{5}$$

$$C_{\text{het}} = \frac{A\chi_{\text{het}}^2 + B + 1 + 2\chi_{\text{het}}\left[V\sqrt{B} + T(V + \chi_{\text{line}})\right] + 2T(V^2 - 1)}{T^2(V + \chi_{\text{tot}})^2}, \tag{6}$$

$$D_{\text{het}} = \left[\frac{V + \sqrt{B}\chi_{\text{het}}}{T(V + \chi_{\text{tot}})}\right]^2.$$

Equations (2)–(6) are the trusted-detector expressions of Refs. [22,23], in which the detector inefficiency and electronic noise are modeled as a beam splitter of transmittance $\eta$ whose second input is one mode of a thermal EPR state of variance $v = 1 + v_{\text{el}}/(1 - \eta)$ for homodyne and $v = 1 + 2v_{\text{el}}/(1 - \eta)$ for heterodyne detection, so that $v_{\text{el}}$ is the electronic noise of each balanced detector in SNU. We verified them against a direct numerical evaluation of the covariance matrices, conditional states and symplectic spectra of this purification, with relative deviations below $3 \times 10^{-5}$ over 800 random parameter sets. Treating the detector noise as trusted is the usual practical assumption; it requires the noise to be calibrated and not accessible to the eavesdropper [24].

For each $(T, \xi)$ there is an optimum modulation variance $V_A^{\text{opt}} \leq V_{A,\text{max}}$ that maximizes $K$, where $V_{A,\text{max}}$ is the largest variance the modulator can produce. It plays the role of the optimum mean photon number $\mu_{\text{opt}}$ in the DV model [8], and it is through this optimization that the cores become coupled.

### *3.2 Inter-core crosstalk as excess noise*

Inter-core crosstalk in MCFs results from random phase-matching events along the fiber and is described by the coupled power equations $dP_n/dz = -\alpha P_n + \sum_{m \neq n} \bar{h}_{mn} (P_m - P_n)$, where $\bar{h}_{mn}$ is the average power-coupling coefficient (PCC) between cores $m$ and $n$ [25]. With uniform loss their solution is

$$\mathbf{P}(L) = T\,\mathbf{G}(L)\,\mathbf{P}(0), \qquad \mathbf{G}(L) = \exp\left[\left(\mathbf{H} - \text{diag}(\mathbf{H1})\right)L\right], \tag{7}$$

where $T = 10^{-\alpha L/10}$ is the fiber transmittance, $\mathbf{H}$ the matrix of PCCs and $G_{mn}$ the fraction of the power launched in core $m$ that reaches the output of core $n$. A core keeps the fraction $G_{nn} \leq 1$ of its own power, so its effective transmittance is $T_n = TG_{nn}$; the power coupled out of core $n$ is a loss that can be attributed to the eavesdropper. For two cores, $G_{mn}/G_{nn} = \tanh(\bar{h}_{mn}L)$, which is the end-to-end crosstalk $XT_{mn}$ defined at the fiber output and used in Ref. [8]; for the seven-core fibers considered here, Eq. (7) also includes multi-hop coupling and differs from the pairwise expression by less than 3% for $\bar{h}L \leq 10^{-2}$.

At the quantum level the MCF acts as a passive, slowly varying linear network, so the mode received by Bob #$n$ is $\hat{a}_n^{\text{out}} = \sum_m t_{mn}\,\hat{a}_m + \hat{v}_n$, with $\langle |t_{mn}|^2 \rangle = TG_{mn}$, random phases of $t_{mn}$ ($m \neq n$) relative to the LO, and $\hat{v}_n$ a combination of vacuum modes that preserves the commutation relations. The data encoded in core $m$ are independent of those of core $n$. Averaged over them, a Gaussian-modulated quantum neighbor adds $TG_{mn}V_{A,m}$ SNU to each measured quadrature, because the leaked coherent states have quadrature means of variance $TG_{mn}V_{A,m}$ and their vacuum noise is already part of $\hat{v}_n$. A classical neighbor carrying $n_c$ photons in the LO mode, with a phase that is random with respect to the LO, adds $2TG_{mn}n_c$ SNU. Referring these contributions to the input of the channel of transmittance $T_n$, the excess noise of quantum core $n$ is

$$\xi_n = \xi_0 + \kappa_q \sum_{m \in \mathcal{Q}, m \neq n} X_{mn}\,V_{A,m} + 2\kappa_c\,n_c \sum_{m \in \mathcal{C}} X_{mn}\,, \qquad X_{mn} = \frac{G_{mn}}{G_{nn}} \simeq \tanh(\bar{h}_{mn}L), \tag{8}$$

and the key rate of core $n$ follows from Eqs. (1)–(6) with $T \rightarrow T_n$ and $\xi \rightarrow \xi_n$. Here $\mathcal{Q}$ and $\mathcal{C}$ are the sets of quantum and classical cores, $\xi_0$ is the intrinsic excess noise of the link (modulation imperfections, phase noise), and $\kappa_q, \kappa_c \in [0,1]$ are the overlaps of the leaked quantum and classical light with the LO mode in time, frequency and polarization. Crosstalk in MCFs is randomly polarized, so $\kappa \approx 1/2$ is expected even for co-wavelength channels; we use $\kappa = 1$ as the worst case. Equation (8) is the CV counterpart of Eqs. (8)–(11) of Ref. [8].

The photon number $n_c$ is the number of classical photons per LO-matched temporal-spectral mode, that is, the spectral density of the classical channel in photon units at the CV frequency. For a classical channel of power $P_c$ and bandwidth $B_c$ centered on the CV band, and a CV symbol rate $R_s$,

$$n_c \simeq \frac{P_c}{h\nu_0 \max(B_c, R_s)}. \tag{9}$$

For the classical transmitter assumed in Ref. [8], 1 mW at 1550 nm with $\mu_c = 10^6$ photons per pulse, that is, a pulse rate of 7.8 GHz, Eq. (9) gives $n_c \approx 10^6$ for any $R_s \leq 7.8$ GBd: the value $n_c = 10^6$ used below therefore describes the same classical channel as the DV analysis, placed at the CV wavelength. A narrowband line of the same power within the CV band, such as a transmitted LO or a pilot tone, gives much more, $n_c \approx 7.8 \times 10^7$ for $R_s = 100$ MBd. The factor $\kappa_c$ then captures the additional rejection obtained when the classical channel is detuned from the LO or occupies a different time slot, which in DV-QKD requires narrowband optical filtering and gating.

Two points concern the validity of this treatment. First, crosstalk light is not Gaussian, and in MCFs its power fluctuates in time and wavelength around the mean given by Eq. (7) [25]. The key rate, however, is computed from the covariance matrix estimated over each block, and the Gaussian state with that covariance matrix minimizes the key rate against collective attacks [20,21]; using the mean crosstalk is therefore valid provided parameter estimation and key generation use the same block. Second, Eq. (8) assigns all crosstalk noise to the eavesdropper, which is conservative: noise from a quantum neighbor whose data are known to the network operator could in principle be subtracted.

Two features of Eq. (8) drive the results of Section 5. First, crosstalk among quantum cores is proportional to the modulation variance of the neighbors, typically $V_A \approx 4$–$40$ SNU, whereas in DV-QKD it is proportional to a mean photon number $\mu \approx 0.1$–$0.5$. Second, at short distance the classical contribution reduces to $\xi_c \approx 2\kappa_c n_c \bar{h} L$ per neighbor, so the crosstalk-limited reach depends only on the product $\kappa_c n_c \bar{h}$.

Reference [8] used $XT_{mn} = \tanh(\bar{h}_{mn} L)$ without the propagation loss of the leaked light and without signal depletion, which corresponds to dividing the crosstalk terms of Eq. (8) by $T$ and setting $T_n = T$. Because $XT_{mn}$ is defined at the fiber output, where both the signal and the leaked light have been attenuated, Eqs. (7)–(8) are the physically consistent choice. We refer to the two options as the *physical* and the *lossless-crosstalk* (LC) conventions and report both, the latter only for direct comparison with Ref. [8]; unless stated otherwise, results use the physical convention, applied identically to the CV and DV models.

### *3.3 Coupled optimization of the modulation variances*

Since $\xi_n$ depends on the modulation variances of the neighbors, the optimum $V_{A,n}$ of each core depends on the others. We define the operating point as the fixed point of the best-response map

$$V_{A,n} = \operatorname{argmax}_{0 < V_A \leq V_{A,\max}} K\left(V_A;\, T_n,\, \xi_n(\mathbf{V}_{A,-n})\right), \qquad n \in \mathcal{Q}, \tag{10}$$

where $\mathbf{V}_{A,-n}$ contains the variances of all cores except $n$. Equation (10) replaces the $N_q$ coupled implicit QBER equations of Ref. [8]. It is solved by sequential (Gauss–Seidel) updates starting from the crosstalk-free optimum at the shortest distance and, for each longer distance, from the solution at the previous one (numerical continuation). A core whose best key rate is not positive switches its transmitter off ($V_{A,n} = 0$), which is the CV analog of the collapse of $\mu_{\text{opt}}$ in the DV model.

Two properties of Eq. (10) explain the discontinuities that appear in Section 5. First, the switch-off is abrupt in $V_{A,n}$. As $\xi_n$ grows, the maximum of $K$ decreases continuously to zero, but the optimum modulation variance barely moves: for $L = 83$ km it changes only from 3.88 to 3.86 SNU when $\xi$ increases from 0.03 to 0.07 SNU. A core therefore stops producing key while it still launches $V_A \approx 4$–6 SNU, and when it switches off, the crosstalk it caused disappears at once. The key rate of the core that switches off falls continuously to zero, but its neighbors jump upward. The DV model of Ref. [8] contains the same mechanism, in a weaker form: through the $\mu(1 - \mu)$ signal term of Eq. (11) of that work, $Q_n$ and $\mu_{\text{opt},n}$ form a positive feedback loop that collapses while $\mu_{\text{opt},n}$ is still ≈0.2 in the cases considered here. Second, the fixed point need not be unique near a switch-off. When a core switches off, its neighbors raise their own $V_A$, which adds noise to the switched-off core, so the configurations with the core on and off can both be self-consistent over a short distance range (about 0.7 km for the central core in Section 5.1). Continuation selects the configuration reached by increasing $L$ from short distances, so every key-rate curve ends by falling continuously to zero. When several symmetric cores reach zero simultaneously, the order of the sequential updates decides which of the equivalent symmetric configurations survives.

This fixed point describes transmitters that optimize their own rate without coordination. A network operator can instead choose which quantum cores to light, and we therefore also compute the cooperative allocation

$$\mathcal{S}^\star = \operatorname{argmax}_{\mathcal{S} \subseteq \mathcal{Q}} \sum_{n \in \mathcal{S}} K_n \left(\mathbf{V}_A^{\mathcal{S}}\right), \tag{11}$$

where $\mathbf{V}_A^{\mathcal{S}}$ is the fixed point of Eq. (10) in which the cores of the active set $\mathcal{S}$ are kept on, and sets in which an active core would have $K_n \leq 0$ are discarded. For $N_q \leq 7$ all $2^{N_q}$ subsets are enumerated. Because the aggregate rate of Eq. (11) is the maximum of functions that are continuous in $L$, it is itself continuous, which makes it free of the jumps of the non-cooperative solution.

### *3.4 Reference DV model*

For comparison we solve the decoy-state BB84 model of Ref. [8,26] with the parameters of its Table 2, except for the dark-count probability, which we set to $d_B = 0.98 \times 10^{-5}$ per gate. With this value, the model reproduces the single-core reach of ≈118 km of Fig. 5(d) of Ref. [8]; the value in its Table 2, $0.98 \times 10^{-6}$, gives ≈169 km. The reach of ≈2.1 km with a classical channel in the central core, shown in Fig. 6(a) of that work, is reproduced with either value. All six nearest neighbors of the central core are included. With the lossless-crosstalk convention the central core of the moderate-crosstalk fiber then reaches 28 km, whereas Fig. 5(b) of Ref. [8] shows ≈53 km, a value obtained only if the central core couples to three neighbors. With the physical convention, the DV model uses the same coupling matrix $\mathbf{G}(L)$ as the CV model: the signal term of core $n$ is multiplied by $TG_{nn}$, and the crosstalk photons from core $m$ by $TG_{mn}$.

## 4. Fiber and system parameters

We use the three 7-core fibers analyzed in Ref. [8]: two homogeneous MCFs with average PCCs between adjacent cores of about $10^{-7}$ $m^{-1}$ (moderate crosstalk) and $10^{-11}$ $m^{-1}$ (low crosstalk), and the heterogeneous trench-assisted design with three core types [27], for which $\bar{h}_{1,2} = 4 \times 10^{-17}$, $\bar{h}_{2,3} = 4 \times 10^{-16}$ and $\bar{h}_{1,3} = 1.5 \times 10^{-15}$ $m^{-1}$ at bending radii above the critical value. Core #1 is the central core; the peripheral ring is #2–#7, with type-B cores at #2, #4, #6 and type-C cores at #3, #5, #7. Only nearest-neighbor PCCs are nonzero, so the central core has six neighbors and each peripheral core three; Eq. (7) adds the weak second-order coupling between non-adjacent cores. The CV system parameters, summarized in Table 1, are typical of recent implementations [12,28]. The bound $V_{A,\text{max}} = 40$ SNU, an assumption of this work that reflects the finite dynamic range of practical modulators, is active only below about 8 km, where the unconstrained optimum grows to several hundred SNU.

**Table 1. CV-QKD system parameters used in the simulations**

| Parameter | Symbol | Value |
| --- | --- | --- |
| Fiber attenuation | $\alpha$ | 0.2 dB/km |
| Detection efficiency | $\eta$ | 0.6 |
| Electronic noise | $v_{el}$ | 0.01 SNU |
| Reconciliation efficiency | $\beta$ | 0.95 |
| Intrinsic excess noise (input-referred) | $\xi_0$ | 0.01 SNU |
| Classical photons in the LO mode | $n_c$ | $10^6$ (swept in Fig. 5) |
| Mode overlap with the LO | $\kappa_q$, $\kappa_c$ | 1 (worst case) |
| Modulation variance | $V_{A,n}$ | optimized, Eqs. (10)–(11) |
| Maximum modulation variance | $V_{A,max}$ | 40 SNU |

To compare the protocols we quote key rates per channel use (per symbol for CV, per pulse for DV). With constant $\beta$, the asymptotic CV key rate of an isolated core decays with distance but does not reach zero; we therefore define the reach as the largest $L$ for which the worst quantum core under consideration keeps $K \geq 10^{-4}$ bit per channel use. With this floor the reach of an isolated CV core is 163 km and that of an isolated DV core is 102 km. Crosstalk-limited reaches, in contrast, are set by $\xi_n$ growing with $L$ and depend only weakly on the floor.

# 5. Results

## *5.1 Quantum channels only*

Figure 1 shows the optimum modulation variance and the key rate per core when all seven cores carry CV-QKD channels. In the low-crosstalk fiber [Figs. 1(c) and 1(d)], all cores behave as isolated single-core links, as in the DV case [8]. In the moderate-crosstalk fiber [Figs. 1(a) and 1(b)] the central core, exposed to six neighbors, stops producing key at 33.0 km (37.3 km with heterodyne detection); at 25 km its excess noise is already 0.13 SNU, against 0.07 SNU for the peripheral cores. The two discontinuities in Fig. 1(b), marked by vertical lines, follow from the mechanism described in Section 3.3. At 33.0 km the central core switches off while still launching $V_A \approx 5.6$ SNU. The excess noise of each peripheral core falls from 0.068 to 0.050 SNU, and its rate increases by about 32%. The six peripheral cores then continue, with a rate below that of an isolated core, until their common rate falls to zero at 82.8 km. At that point three alternate cores must switch off. Once they do, the remaining three have no active neighbors and jump close to the isolated-core rate; the small residual penalty, which grows to 11% at 170 km, is the power they lose by coupling into the dark cores, $G_{nn} < 1$. Which alternate set survives (#3, #5, #7 in Fig. 1) is fixed by the update order and has no physical significance. The deep minimum just before 82.8 km is the price of letting every transmitter decide by itself; an operator would switch cores off earlier, as shown in Fig. 2. Below about 5–8 km the optimum modulation variance is limited by $V_{A,\text{max}}$, which produces the kinks visible in Figs. 1(a) and 1(b).

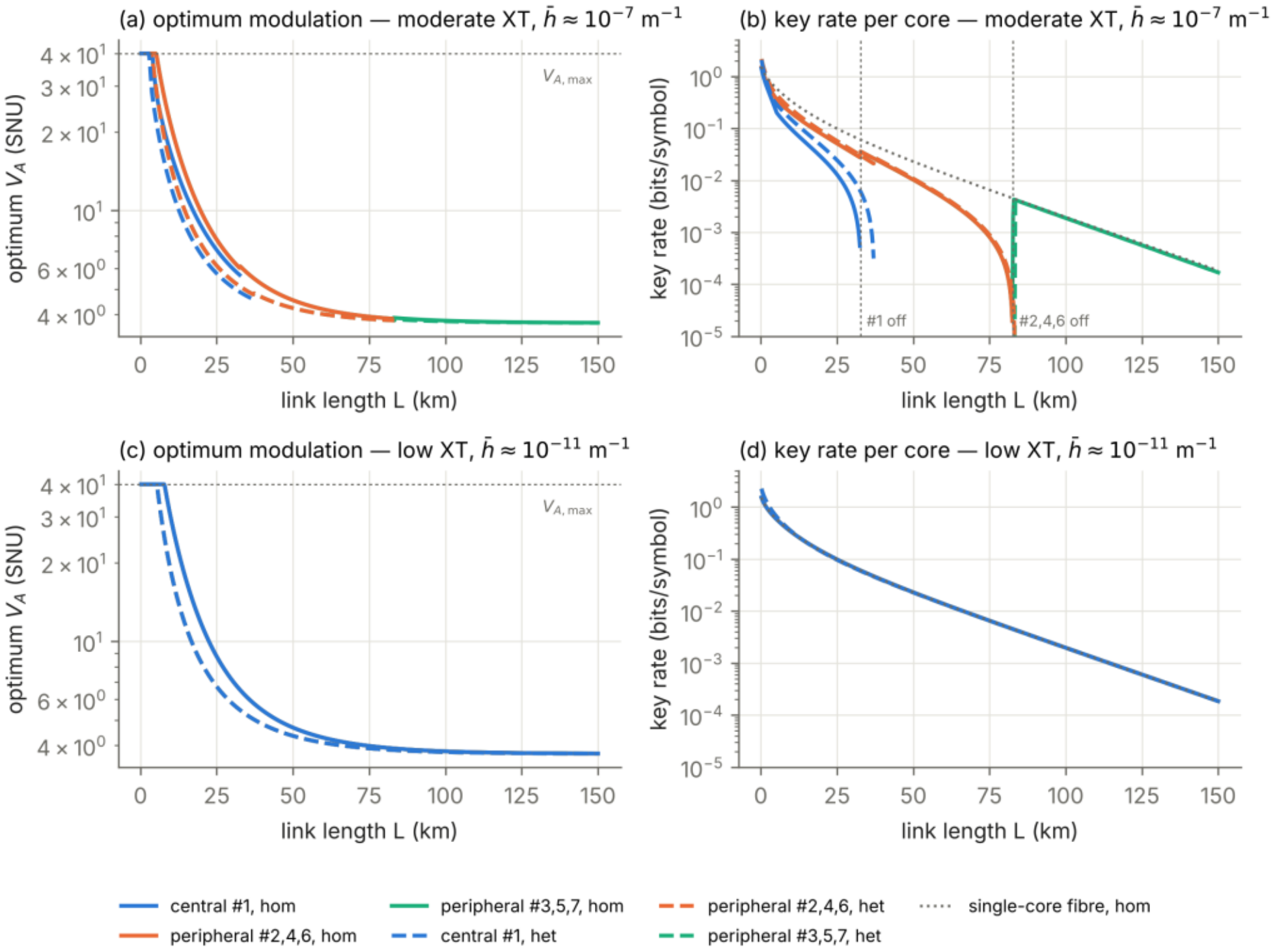

**Fig. 1.** CV-QKD over a 7-core homogeneous MCF carrying only quantum channels. (a), (c) Optimum modulation variance and (b), (d) key rate per core versus link length for (a), (b) moderate crosstalk ($\bar{h} \approx 10^{-7}$ m$^{-1}$) and (c), (d) low crosstalk ($\bar{h} \approx 10^{-11}$ m$^{-1}$). Solid lines, homodyne detection; dashed lines, heterodyne detection; dotted gray line, isolated single-core fiber with homodyne detection; horizontal dotted line in (a), (c), $V_{A,\mathrm{max}}$. Vertical lines in (b) mark where the central core and cores #2, #4, #6 switch off (homodyne); the upward jumps of the remaining cores are caused by the disappearance of that crosstalk. In (c), (d) the curves of all cores coincide. Parameters in Table 1.

With the physical convention the central-core reach is 33 km for CV and 80 km for DV, and the reach with all six peripheral cores active is 81 km for CV and 96 km for DV (Table 2). CV-QKD is thus more sensitive to crosstalk among quantum cores, as anticipated from Eq. (8). The same ordering holds with the lossless-crosstalk convention of Ref. [8], where all reaches are shorter (12 km and 28 km for CV, 28 km and 55 km for DV). A direct comparison of the two protocols is given in Sections 5.4 and 5.5.

Figure 2 compares the non-cooperative fixed point with the cooperative allocation of Eq. (11). Switching off the central core becomes advantageous from about 4 km, and above about 46 km the best allocation lights only three non-adjacent peripheral cores. The cooperative aggregate rate is continuous in $L$, with kinks at the changes of configuration. The gain over the non-cooperative solution is small below 50 km (13% at 20 km), but it grows to a factor of 2.4 at 70 km and 11 at 80 km, and it diverges as the uncoordinated transmitters approach 82.8 km, where they reach the same three-core configuration by themselves. For fibers with moderate crosstalk, core allocation is therefore a design variable of the same importance as the modulation variance.

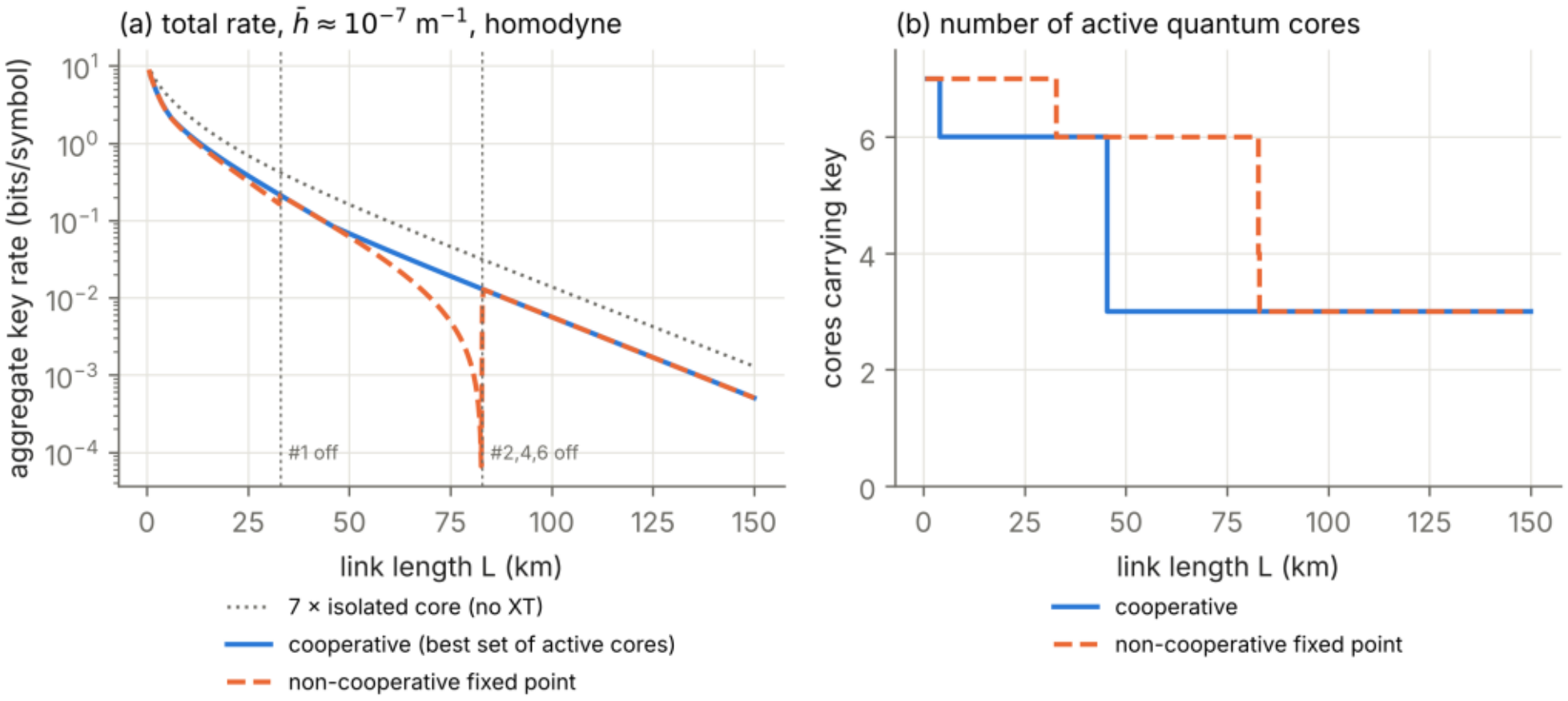

**Fig. 2.** Moderate-crosstalk homogeneous MCF ($\bar{h} \approx 10^{-7}$ m$^{-1}$), quantum channels only, homodyne detection. (a) Aggregate key rate of the cooperative allocation of Eq. (11) (solid), of the non-cooperative fixed point of Eq. (10) (dashed), and of seven isolated cores (dotted). Vertical lines mark the switch-off distances of the non-cooperative solution. (b) Number of cores carrying key in each case.

## *5.2 Coexistence with classical channels*

Figure 3 reproduces the scenario of Fig. 6 of Ref. [8]: one classical channel with $n_c = 10^6$, the 1 mW, 7.8 GHz transmitter of that work, and six quantum channels in the low-crosstalk homogeneous fiber, with full mode overlap ($\kappa_c = 1$). When the classical channel occupies the central core [Fig. 3(a)], all six CV channels reach 10.6 km with homodyne detection (10.2 km with heterodyne), compared with 2.3 km for DV-QKD with the same (physical) convention and 2.1 km with the lossless-crosstalk convention. At 10 km the crosstalk contributes 0.20 SNU of excess noise, consistent with $\xi_c \approx 2 n_c \bar{h} L$. When the classical channel occupies peripheral core #2 [Fig. 3(b)], its three neighbors (#1, #3, #7) are limited in the same way, while the non-adjacent cores #4–#6 are unaffected and reach the isolated-core limit. As in the DV case, the three cores adjacent to a classical core cannot be used for either quantum or classical traffic over metropolitan distances.

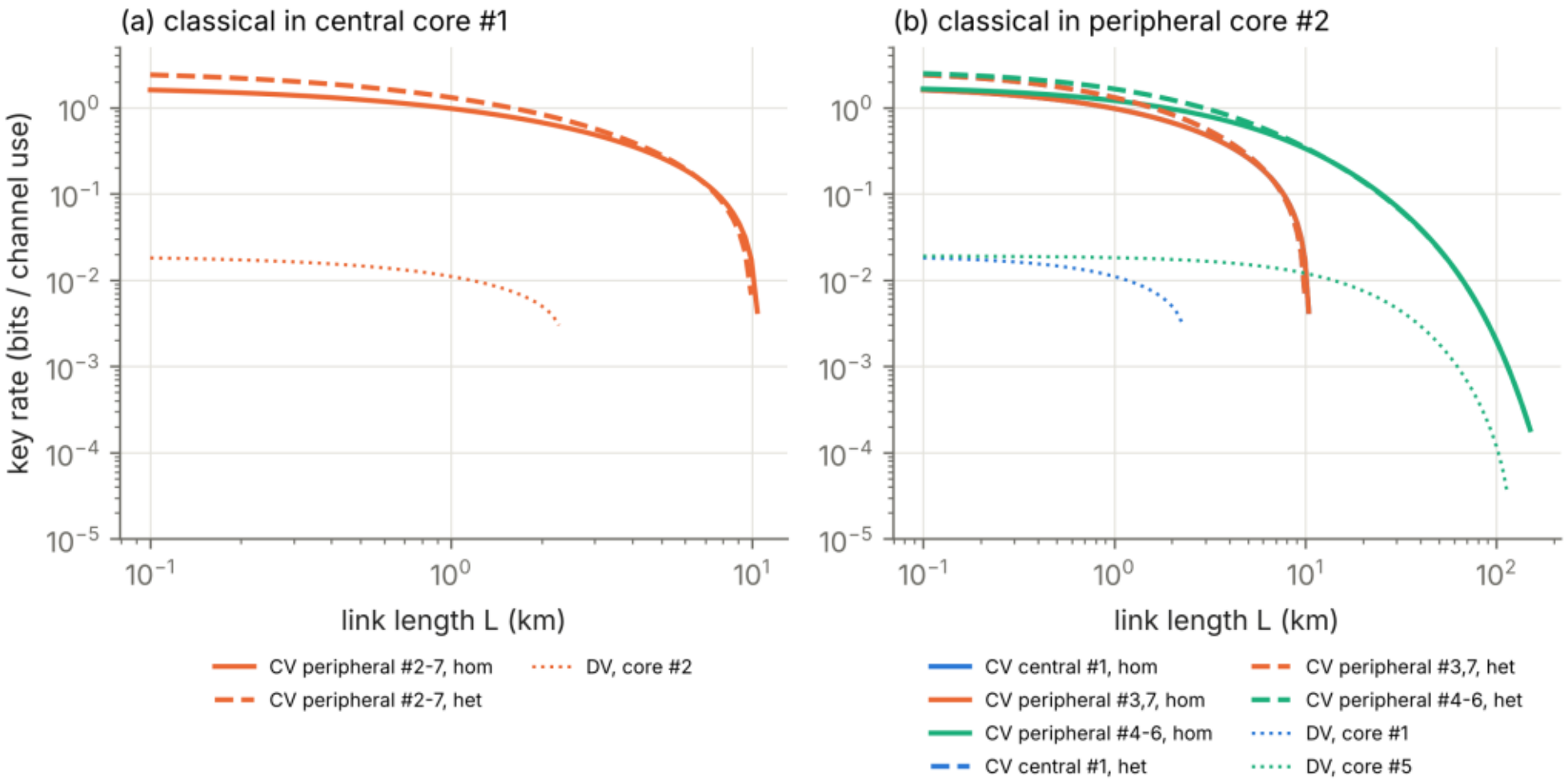

**Fig. 3.** One classical ($n_c = 10^6$, $\kappa_c = 1$) and six quantum channels in a homogeneous MCF with $\bar{h} \approx 10^{-11}$ m$^{-1}$. Classical channel in (a) the central core #1 and (b) the peripheral core #2. Solid

lines, CV homodyne; dashed lines, CV heterodyne; dotted lines, DV decoy-state BB84 model of Ref. [8]. Both protocols use the physical crosstalk convention. The DV curves end at a finite rate because $\mu_{\text{opt}}$ collapses (Section 3.3). In (b) the curve of core #1 overlaps that of cores #3 and #7.

Figure 4 reproduces the four channel maps of Fig. 7 of Ref. [8] for the heterogeneous fiber. To compare directly with that figure, both protocols are shown with the lossless-crosstalk convention used there, which overestimates the crosstalk at long distance. Both then show a penalty at the end of their reach, which is 92–128 km for CV and 83–99 km for DV (Table 2), the most demanding map being a single quantum core surrounded by six classical cores [Fig. 4(d)]. With the physical convention and $n_c = 10^6$, the crosstalk noise of the CV channels stays below $1.5 \times 10^{-3}$ SNU even at 160 km. Every quantum core of either protocol then follows its isolated-core curve (163 km for CV, 102 km for DV). Heterogeneous MCFs therefore remove classical crosstalk as a limiting factor at this classical power level for both protocols.

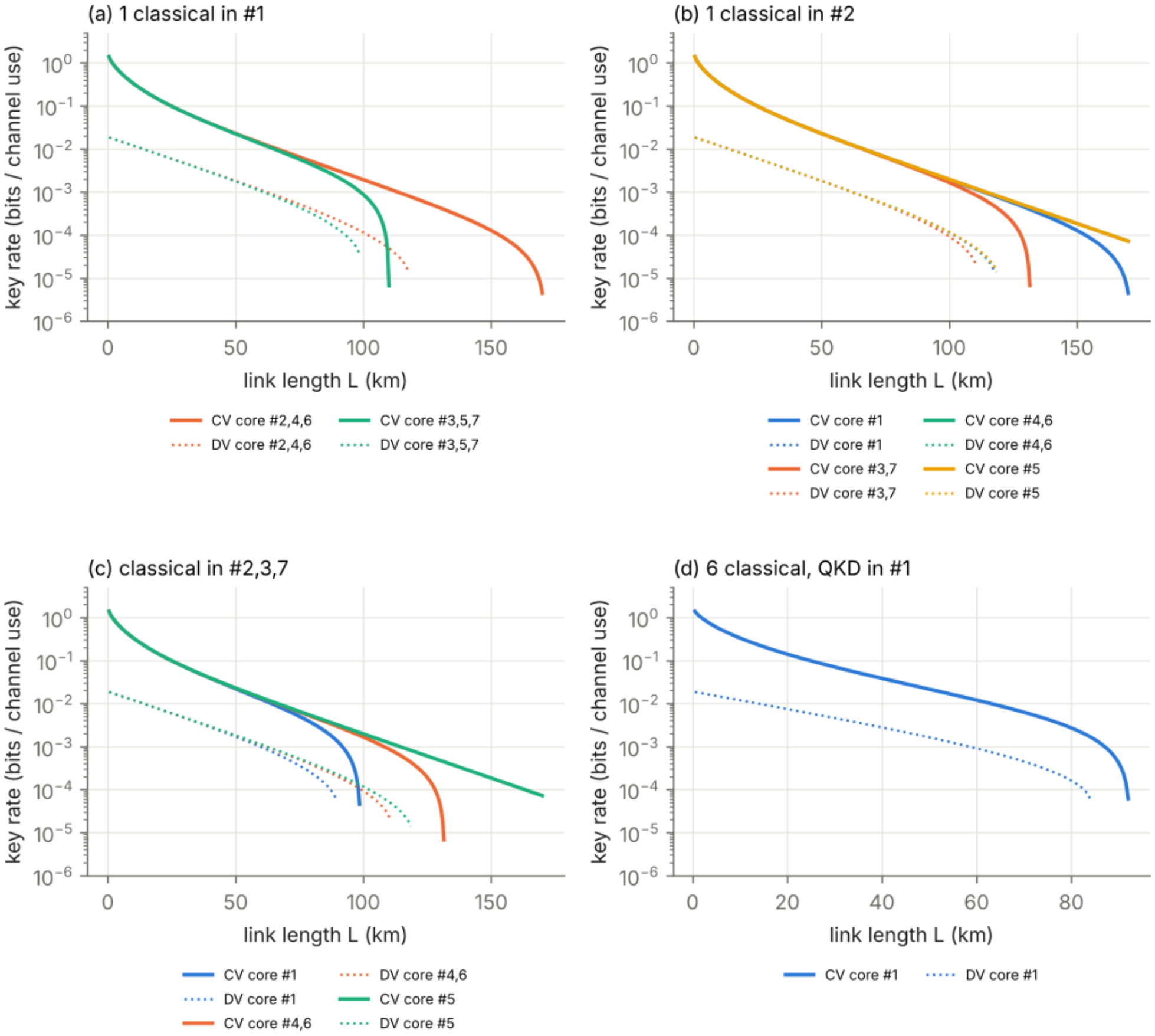

**Fig. 4.** Heterogeneous trench-assisted 7-core MCF: key rate per quantum core for (a) one classical channel in core #1, (b) one classical channel in core #2, (c) classical channels in cores #2, #3 and #7, and (d) six classical channels with a single quantum channel in core #1. Solid lines, CV homodyne; dotted lines, DV decoy-state BB84; both with the lossless-crosstalk convention of Ref. [8], for comparison with Fig. 7 of that work. Curves of different cores overlap where their performance is identical.

### *5.3 Local-oscillator mode selectivity*

The value $n_c = 10^6$ used above describes a broadband classical channel whose spectrum covers the CV band. Equation (9) shows that the relevant quantity for CV-QKD is the number of classical photons in the LO mode, which is much larger for a narrowband line within the CV band, such as a transmitted LO or pilot, and much smaller for a detuned channel. Figure 5 plots the reach of the worst quantum core against $\kappa_c n_c$ when the classical channel occupies the central core. For homogeneous fibers the curves are shifted copies of one another, as expected from the dependence on $\kappa_c n_c \bar{h}$: every decade of LO rejection is worth a decade of PCC reduction. For a 1 mW line within a 100 MHz CV band ($\kappa_c n_c \approx 7.8 \times 10^7$), the reach is 0.2 km for $\bar{h} = 10^{-11}$ $m^{-1}$, 13 km for $10^{-13}$ $m^{-1}$, 55 km for $10^{-14}$ $m^{-1}$ and 135 km for the heterogeneous design. Conversely, 20 dB of isolation between the classical channel of Ref. [8] and the LO mode ($\kappa_c n_c \approx 10^4$) brings the $10^{-11}$ $m^{-1}$ homogeneous fiber, which supports only 10.6 km at $\kappa_c = 1$, to 140 km, and 20 dB of isolation from a 1 mW line within the CV band brings the $10^{-13}$ $m^{-1}$ fiber to 146 km, about 90% of the isolated-core reach.

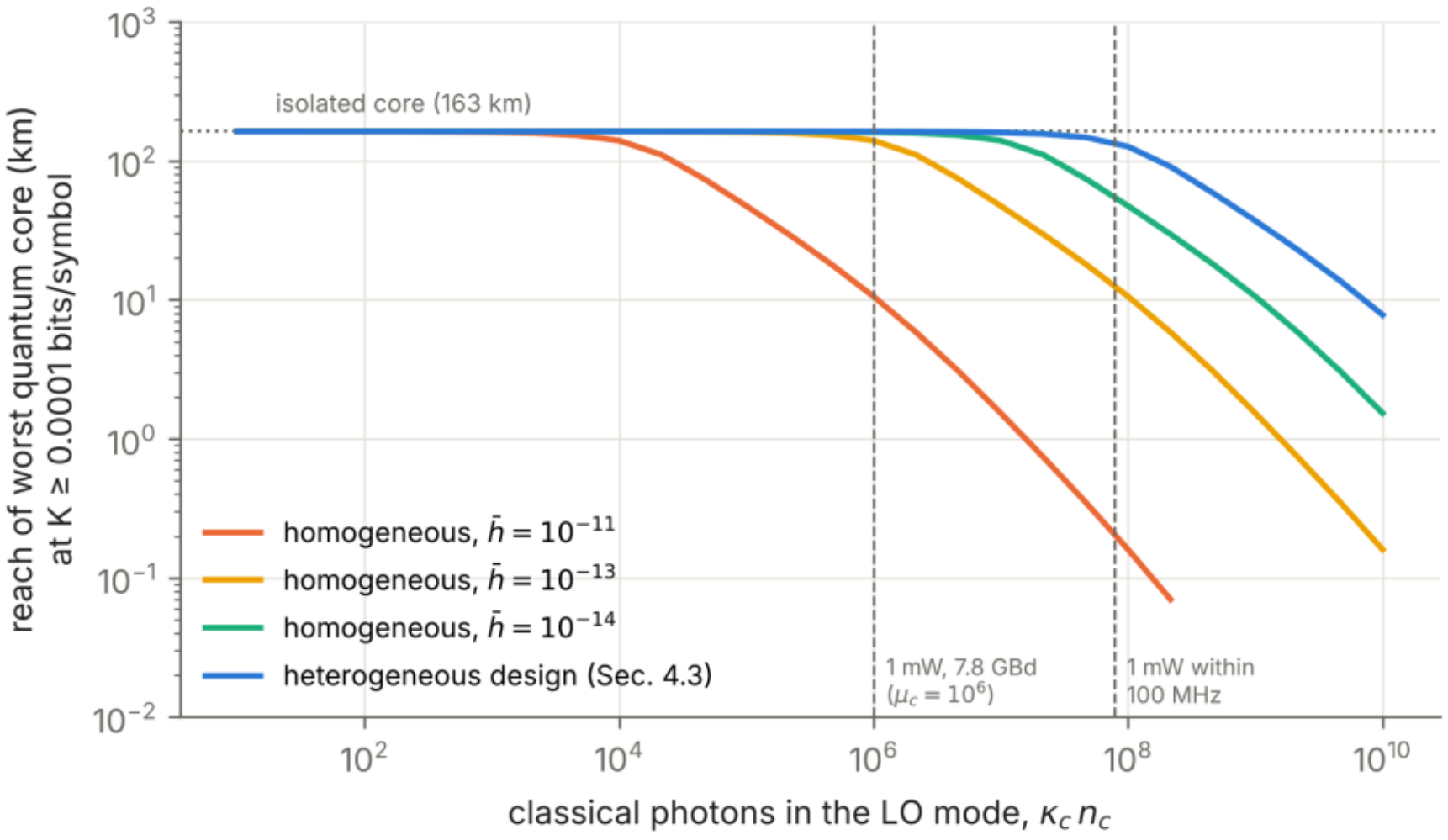

**Fig. 5.** Reach of the worst of six CV-QKD cores (homodyne, $K \geq 10^{-4}$ bit/symbol) versus the number of classical photons in the LO mode, $\kappa_c n_c$, with a classical channel in the central core. Curves from bottom to top: homogeneous MCFs with $\bar{h} = 10^{-11}$, $10^{-13}$ and $10^{-14}$ $m^{-1}$, and the heterogeneous design. Dotted line, isolated-core reach. Vertical dashed lines mark the 1 mW, 7.8 GHz classical channel of Ref. [8] ($n_c = 10^6$) and a 1 mW line within a 100 MHz CV band.

This rejection is intrinsic to coherent detection and complements fiber design. Measurements in a 19-core fiber have shown that the crosstalk-induced excess noise rises sharply when the CV-QKD wavelength coincides with a classical channel and that guard-band allocation restores key generation [15]. The model quantifies this trade-off: in the heterogeneous fiber, even $\kappa_c n_c = 10^9$ still allows 37 km.

### *5.4 Comparison with DV-QKD*

Figure 6 compares the two protocols on the same fibers, with the same (physical) crosstalk convention. Because the key rates are expressed per symbol for CV and per pulse for DV, Figs. 6(b) and 6(d) show the crosstalk penalty, defined as the key rate of a core divided by that of an isolated core of the same protocol and length. With quantum channels only [Figs. 6(a) and 6(b)], CV-QKD is clearly more sensitive. At 25 km the central CV core keeps 13% and the peripheral CV cores 52% of the isolated-core rate, against 72% and 85% for DV, and even at 5 km the peripheral CV cores lose about 37%. The DV curves also show a jump, at 84.1 km, where the DV central core collapses with $\mu_{\text{opt}} \approx 0.20$. The rate of the peripheral DV cores increases by 9%, against 32% in CV at 33.0 km, because a collapsing DV core stops leaking about 0.2 photons per pulse, whereas a CV core stops leaking $V_A \approx 5.6$ SNU. With a classical channel in the central core [Figs. 6(c) and 6(d)], the ordering is reversed: CV keeps more than 65% of its isolated-core rate up to 2.3 km, where DV stops producing key, and extends to 10.6 km.

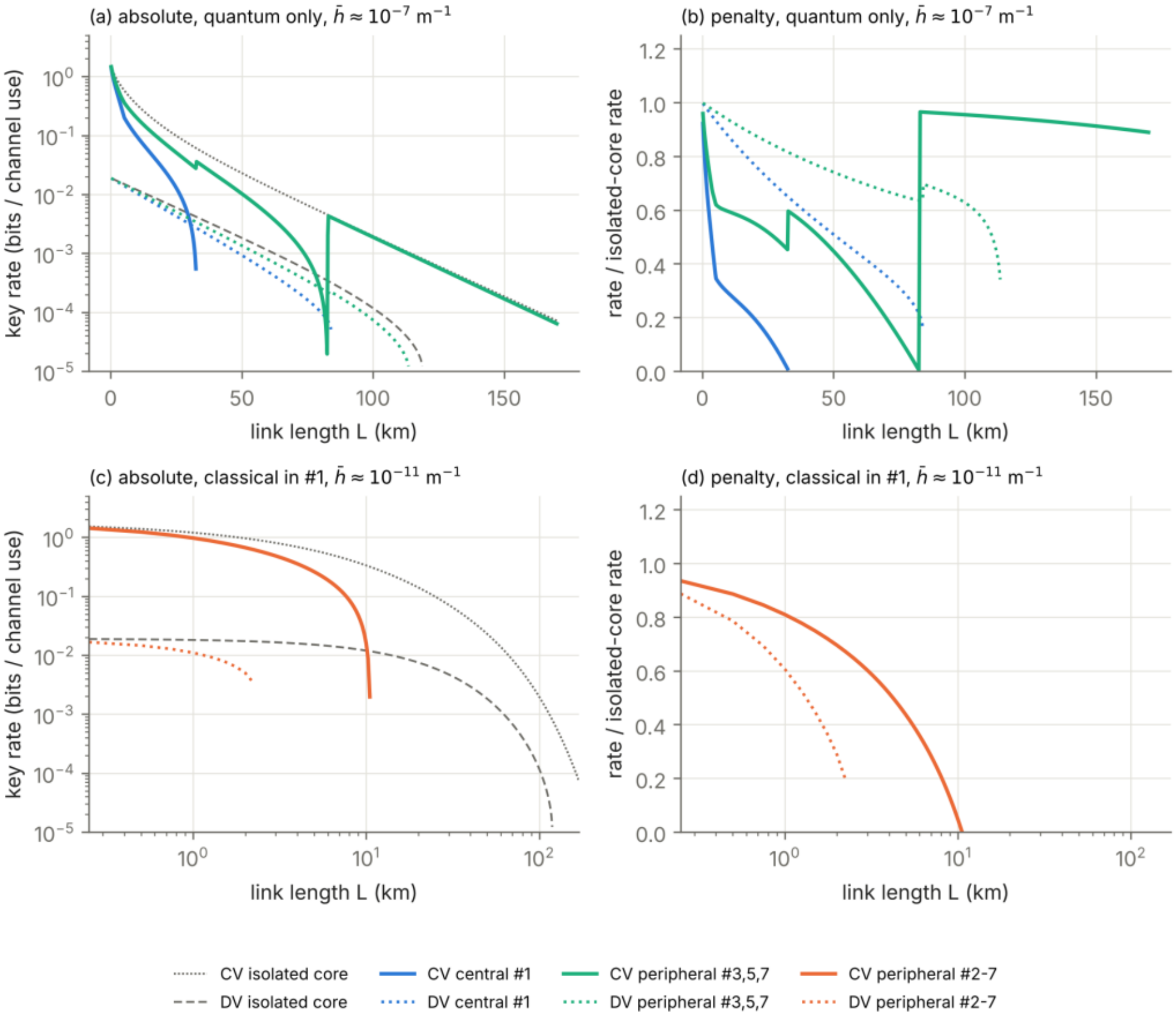

**Fig. 6.** Direct comparison of CV-QKD (homodyne, solid) and DV-QKD (decoy-state BB84, dotted) on the same 7-core fibers with the physical crosstalk convention. (a), (b) Quantum channels only, $\bar{h} \approx 10^{-7}$ $m^{-1}$; (c), (d) one classical channel in core #1, $\bar{h} \approx 10^{-11}$ $m^{-1}$. (a), (c) Key rate per channel use; gray lines, isolated-core rates. (b), (d) Crosstalk penalty: rate divided by the isolated-core rate of the same protocol.

Table 2 lists the reach of every scenario for both protocols and both crosstalk conventions. Three conclusions hold regardless of the convention. First, crosstalk among quantum cores penalizes CV-QKD more than DV-QKD. Second, a classical neighbor with the power and bandwidth assumed in Ref. [8] in a homogeneous fiber with $\bar{h} \approx 10^{-11}$ $m^{-1}$ limits CV-QKD to about 8–11 km and DV-QKD to about 2 km. Third, in the heterogeneous fiber both protocols support every channel map, and CV-QKD reaches farther than DV-QKD under the same assumptions.

**Table 2. Reach (km) of the worst quantum core at a key rate of $10^{-4}$ bit per channel use[a]**

| Scenario | DV (LC) | DV (Ph) | CV hom (LC) | CV hom (Ph) | CV het (Ph) |
| --- | --- | --- | --- | --- | --- |
| Quantum only, $h \approx 10^{-7}$, central #1 | 28 | 80 | 12 | 33 | 37 |
| Quantum only, $h \approx 10^{-7}$, six peripheral | 55 | 96 | 28 | 81 | 82 |
| Quantum only, $h \approx 10^{-11}$, all cores | 102 | 102 | 144 | 163 | 163 |
| Classical #1, $h \approx 10^{-11}$ | 2.1 | 2.3 | 8.0 | 10.6 | 10.2 |

| Scenario | DV (LC) | DV (Ph) | CV hom (LC) | CV hom (Ph) | CV het (Ph) |
| --- | --- | --- | --- | --- | --- |
| Classical #2, $h \approx 10^{-11}$, adjacent cores | 2.1 | 2.3 | 8.0 | 10.6 | 10.2 |
| Classical #2, $h \approx 10^{-11}$, cores #4–#6 | 102 | 102 | 158 | 163 | 163 |
| Heterogeneous, classical #1 | 93 | 102 | 109 | 163 | 163 |
| Heterogeneous, classical #2 | 99 | 102 | 128 | 163 | 163 |
| Heterogeneous, classical #2, #3, #7 | 87 | 102 | 98 | 162 | 162 |
| Heterogeneous, six classical | 83 | 102 | 92 | 162 | 162 |

[a]LC, lossless-crosstalk convention of Ref. [8]; Ph, physical convention, Eqs. (7)–(8). h in $m^{-1}$; $n_c = 10^6$ and $\kappa_c = 1$ for classical channels. Values of 163 km and 102 km correspond to the isolated-core reach of CV and DV at this rate floor.

## *5.5 Trade-offs with respect to the DV-QKD results of Ref. [8]*

Table 3 sets the CV results of this work against the conclusions published for DV-QKD in Ref. [8] for the same fibers and channel maps, together with the ratio of CV to DV key rates per channel use at 25 km computed with both models under the physical convention. At equal symbol and pulse rates, this ratio is the ratio of secret-key throughputs.

**Table 3. CV-QKD results of this work compared with the DV-QKD conclusions of Ref. [8][a]**

| Scenario | DV-QKD, Ref. [8] | CV-QKD, this work | $K_{CV}/K_{DV}$ at 25 km |
| --- | --- | --- | --- |
| Quantum only, $h \approx 10^{-7}$ | ≥6 identical cores up to ≈40 km; central core ≈53 km (Fig. 5) | Central core 33 km; six peripheral 81 km; three alternate cores to 163 km | 3 (central), 10 (peripheral) |
| Quantum only, $h \approx 10^{-11}$ | 7 identical cores, ≈100 km, >1 kb/s per core | 7 identical cores, 163 km (asymptotic) | 17 |
| Classical in #1, $h \approx 10^{-11}$ | Reach 2–2.5 km (Fig. 6a) | Reach 10.6 km (8.0 km, LC) | No key in either; 134 at 2 km |
| Classical in #2, $h \approx 10^{-11}$ | #1, #3, #7 unusable; #4–#6 unaffected (Fig. 6b) | Same partition; #1, #3, #7 to 10.6 km | 17 (#4–#6) |
| Heterogeneous MCF, 1–6 classical cores | Coexistence up to ≈80–100 km (Fig. 7) | 92–128 km (LC); isolated-core limited, 162–163 km (Ph) | 17 |

[a]DV entries are the values stated in Ref. [8], obtained with the lossless-crosstalk convention. CV reaches at $K \geq 10^{-4}$ bit/symbol, homodyne, physical convention unless marked LC. The rate ratio uses the DV model of Section 3.4 and assumes equal symbol and pulse rates.

The comparison identifies where each technology is preferable for SDM networks. CV-QKD gives a key rate per channel use 13–28 times higher than DV-QKD between 10 and 80 km whenever crosstalk is not the limiting factor (low-crosstalk homogeneous fibers carrying only quantum channels, cores not adjacent to classical channels, and heterogeneous fibers), and its asymptotic reach is longer. It also tolerates classical neighbors better: with the classical transmitter of Ref. [8] it extends the coexistence reach in a homogeneous $10^{-11}$ $m^{-1}$ fiber from 2–2.5 km to about 10 km, and the LO mode selectivity offers a further, fiber-independent route to isolation that DV-QKD can only obtain through narrowband optical filtering. Conversely, DV-QKD is clearly more robust to crosstalk among quantum cores. In the moderate-crosstalk fiber the DV central core reaches about 2.4 times farther than its CV counterpart, and DV keeps six or seven cores active to about 80 km, whereas CV must either accept a strong penalty or light only three non-adjacent cores beyond about 46 km. For homogeneous fibers with moderate crosstalk, dense quantum-only SDM therefore favors DV-QKD, or CV-QKD with cooperative core allocation; for fibers that must carry classical traffic, CV-QKD is preferable.

Several factors outside the present model shift this balance and should be weighed alongside Table 3. The practical clock rates differ: DV systems are limited by single-photon detector gating, dead time and saturation, and CV systems by the bandwidth of the coherent receiver and the cost of reconciliation at low signal-to-noise ratio. Finite-size effects penalize CV-QKD more strongly at long distance [29,30], so the advantage of CV-QKD beyond about 80 km is likely to be smaller than the asymptotic figures suggest. On the other hand, CV-QKD uses room-temperature telecom receivers, one per core, which favors integration with SDM transceivers.

## 6. Discussion

The asymptotic key rates used here overestimate the performance of practical systems at long distance. Finite-size effects [29] and the decrease of the reconciliation efficiency at low signal-to-noise ratio [30] shorten the isolated-core reach, so the absolute CV distances near 160 km should be read as upper bounds, although long-distance CV-QKD has been demonstrated over 202.81 km with ultralow-loss fiber and careful noise control [28]. Crosstalk-limited reaches are less affected, because they are set by the steep growth of $\xi_n$ with $L$.

Several effects are left out of Eq. (8) and can be added within the same framework. Spontaneous Raman scattering generated by classical channels is broadband, so it is not rejected by the LO in the way that the classical carrier is, and it can dominate once $\kappa_c$ is small [7,13]. Phase noise between the signal and a locally generated LO contributes to $\xi_0$; transmitting the LO or a pilot in an adjacent core of the same cladding [16] may reduce it, at the cost of an additional bright neighbor, which Eq. (9) and Fig. 5 show to be demanding because its power is concentrated in the CV band. The choice between the two crosstalk conventions changes the numbers substantially, particularly for CV-QKD, where the lossless-crosstalk convention makes the input-referred noise grow as $1/T$; experimental calibration of end-to-end crosstalk is therefore essential for reliable planning.

The model extends directly to fibers with more cores, where cores have different numbers of neighbors, and to combined SDM and wavelength-division multiplexing, through the overlap factors $\kappa_q$ and $\kappa_c$. The cooperative allocation of Eq. (11) becomes a combinatorial problem for large core counts, for which heuristics such as graph coloring of the core-adjacency graph are natural candidates.

## 7. Conclusion

We have extended a crosstalk-aware model of SDM-QKD in multicore fibers from decoy-state BB84 to Gaussian-modulated coherent-state CV-QKD. Inter-core crosstalk, obtained from the exact solution of the coupled power equations, enters as untrusted excess noise proportional to the neighbors' modulation variance and to the classical photon number in the LO mode, and the per-core modulation variances become coupled optimization variables. For 7-core fibers, CV-QKD is more sensitive than DV-QKD to crosstalk among quantum cores. For such crosstalk, choosing the active cores cooperatively increases the aggregate key rate by factors of 2.4 to 11 between 70 and 80 km and removes the discontinuities of the uncoordinated solution. CV-QKD is more tolerant of classical neighbors, reaching about 10 km instead of about 2 km in a homogeneous fiber with $\bar{h} \approx 10^{-11}$ $m^{-1}$, and gives a higher key rate per channel use wherever crosstalk is not limiting (13–28 times between 10 and 80 km). Heterogeneous trench-assisted fibers remove the classical-crosstalk penalty for both protocols, and the mode selectivity of the LO provides additional isolation that trades directly against the fiber coupling coefficient.

**Funding.** The authors wish to acknowledge the funding from Generalitat Valenciana Consolidación del Plan Complementario de Comunicación Cuántica, COMCUANTICA 2026

**Disclosures.** The authors declare no conflicts of interest.

**Data availability.** The simulation code and data underlying the results presented in this paper are not publicly available at this time but may be obtained from the authors upon request.

## References

1. N. Gisin, G. Ribordy, W. Tittel, and H. Zbinden, “Quantum cryptography,” Rev. Mod. Phys. **74**(1), 145–195 (2002).
2. S. Pirandola, U. L. Andersen, L. Banchi, *et al*., “Advances in quantum cryptography,” Adv. Opt. Photonics **12**(4), 1012–1236 (2020).
3. D. J. Richardson, J. M. Fini, and L. E. Nelson, “Space-division multiplexing in optical fibres,” Nat. Photonics **7**(5), 354–362 (2013).
4. J. F. Dynes, S. J. Kindness, S. W.-B. Tam, *et al*., “Quantum key distribution over multicore fiber,” Opt. Express **24**(8), 8081–8087 (2016).
5. G. Cañas, N. Vera, J. Cariñe, *et al*., “High-dimensional decoy-state quantum key distribution over multicore telecommunication fibers,” Phys. Rev. A **96**(2), 022317 (2017).
6. Y. Ding, D. Bacco, K. Dalgaard, *et al*., “High-dimensional quantum key distribution based on multicore fiber using silicon photonic integrated circuits,” npj Quantum Inf. **3**, 25 (2017).
7. Q. Wu, D. Ribezzo, G. Di Sciullo, *et al*., “Integration of quantum key distribution and high-throughput classical communications in field-deployed multi-core fibers,” Light Sci. Appl. **14**, 274 (2025).
8. M. Ureña, I. Gasulla, F. J. Fraile, and J. Capmany, “Modeling optical fiber space division multiplexed quantum key distribution systems,” Opt. Express **27**(5), 7047–7063 (2019).
9. F. Grosshans and P. Grangier, “Continuous variable quantum cryptography using coherent states,” Phys. Rev. Lett. **88**(5), 057902 (2002).
10. F. Grosshans, G. Van Assche, J. Wenger, *et al*., “Quantum key distribution using gaussian-modulated coherent states,” Nature **421**(6920), 238–241 (2003).
11. C. Weedbrook, S. Pirandola, R. García-Patrón, *et al*., “Gaussian quantum information,” Rev. Mod. Phys. **84**(2), 621–669 (2012).
12. F. Laudenbach, C. Pacher, C.-H. F. Fung, *et al*., “Continuous-variable quantum key distribution with Gaussian modulation—the theory of practical implementations,” Adv. Quantum Technol. **1**(1), 1800011 (2018).
13. R. Kumar, H. Qin, and R. Alléaume, “Coexistence of continuous variable QKD with intense DWDM classical channels,” New J. Phys. **17**(4), 043027 (2015).
14. T. A. Eriksson, T. Hirano, B. J. Puttnam, *et al*., “Wavelength division multiplexing of continuous variable quantum key distribution and 18.3 Tbit/s data channels,” Commun. Phys. **2**, 9 (2019).
15. T. A. Eriksson, B. J. Puttnam, G. Rademacher, *et al*., “Crosstalk impact on continuous variable quantum key distribution in multicore fiber transmission,” IEEE Photonics Technol. Lett. **31**(6), 467–470 (2019).
16. S. Sarmiento, S. Etcheverry, J. Aldama, *et al*., “Continuous-variable quantum key distribution over a 15 km multi-core fiber,” New J. Phys. **24**(6), 063011 (2022).
17. B. Qi, P. Lougovski, R. Pooser, *et al*., “Generating the local oscillator “locally” in continuous-variable quantum key distribution based on coherent detection,” Phys. Rev. X **5**(4), 041009 (2015).
18. D. Huang, P. Huang, D. Lin, and G. Zeng, “High-speed continuous-variable quantum key distribution without sending a local oscillator,” Opt. Lett. **40**(16), 3695–3698 (2015).
19. D. B. S. Soh, C. Brif, P. J. Coles, *et al*., “Self-referenced continuous-variable quantum key distribution protocol,” Phys. Rev. X **5**(4), 041010 (2015).
20. R. García-Patrón and N. J. Cerf, “Unconditional optimality of Gaussian attacks against continuous-variable quantum key distribution,” Phys. Rev. Lett. **97**(19), 190503 (2006).
21. M. Navascués, F. Grosshans, and A. Acín, “Optimality of Gaussian attacks in continuous-variable quantum cryptography,” Phys. Rev. Lett. **97**(19), 190502 (2006).
22. J. Lodewyck, M. Bloch, R. García-Patrón, *et al*., “Quantum key distribution over 25 km with an all-fiber continuous-variable system,” Phys. Rev. A **76**(4), 042305 (2007).
23. S. Fossier, E. Diamanti, T. Debuisschert, *et al*., “Improvement of continuous-variable quantum key distribution systems by using optical preamplifiers,” J. Phys. B **42**(11), 114014 (2009).
24. S. Pan, D. Monokandylos, and B. Qi, “Detector noise in continuous-variable quantum key distribution,” arXiv:2505.20441 (2025).
25. M. Koshiba, K. Saitoh, K. Takenaga, and S. Matsuo, “Analytical expression of average power-coupling coefficients for estimating intercore crosstalk in multicore fibers,” IEEE Photonics J. **4**(5), 1987–1995 (2012).
26. H.-K. Lo, X. Ma, and K. Chen, “Decoy state quantum key distribution,” Phys. Rev. Lett. **94**(23), 230504 (2005).
27. J. Tu, K. Saitoh, M. Koshiba, *et al*., “Design and analysis of large-effective-area heterogeneous trench-assisted multi-core fiber,” Opt. Express **20**(14), 15157–15170 (2012).
28. Y. Zhang, Z. Chen, S. Pirandola, *et al*., “Long-distance continuous-variable quantum key distribution over 202.81 km of fiber,” Phys. Rev. Lett. **125**(1), 010502 (2020).
29. A. Leverrier, F. Grosshans, and P. Grangier, “Finite-size analysis of a continuous-variable quantum key distribution,” Phys. Rev. A **81**(6), 062343 (2010).
30. P. Jouguet, S. Kunz-Jacques, and A. Leverrier, “Long-distance continuous-variable quantum key distribution with a Gaussian modulation,” Phys. Rev. A **84**(6), 062317 (2011).